\documentclass[a4paper,fleqn]{cas-dc}

\usepackage{amsmath,amssymb,amsfonts}
\usepackage{lmodern}
\usepackage{graphicx}
\usepackage{xurl}
\usepackage{multirow}
\usepackage{booktabs}
\usepackage{bm}
\usepackage[authoryear]{natbib}

\ExplSyntaxOn
\keys_set:nn { stm / mktitle } { nologo = true }
\ExplSyntaxOff

\ExplSyntaxOn
\cs_set:Npn \__first_footerline:
{
  \group_begin:
  \small
  \sffamily
  \ifnum\theblind>0\relax
  \else
    \__short_authors: :~
  \fi
  { \rmfamily \itshape Preprint }
  \group_end:
}
\ExplSyntaxOff

\graphicspath{{./}}

\begin{document}
\let\WriteBookmarks\relax
\def\floatpagepagefraction{1}
\def\textpagefraction{.001}

\shorttitle{Material-Informed Spectral Adaptation for Cerebrovascular Segmentation}

\shortauthors{Huang et al.}

\title[mode=title]{Material-Informed Spectral Adaptation of a Vessel Foundation Model for In Vivo Whole-Brain Cerebrovascular Segmentation in Photon-Counting Micro-CT}

\author[1]{Siyi Huang}[orcid=0009-0009-2829-6425]
\author[2]{Enze Zhou}[orcid=0000-0002-8308-7628]
\author[1]{Xin Han}[orcid=0009-0003-0920-6099]
\author[3]{Zehao Yang}[orcid=0009-0006-1180-9077]
\author[3]{Linhan Yang}[orcid=0009-0008-1926-3755]
\author[3]{Shaoyang Wang}[orcid=0000-0001-6167-8745]
\author[4]{Guanyu Yang}[orcid=0000-0003-3704-1722]
\cormark[1]
\ead{yang.list@seu.edu.cn}
\author[1]{Tianwu Xie}[orcid=0000-0003-3447-7707]
\cormark[1]
\ead{tianwuxie@fudan.edu.cn}
\author[3]{Qian Liu}[orcid=0000-0002-8398-1021]

\affiliation[1]{organization={Institute of Radiation Medicine, Fudan University},
  addressline={2094 Xietu Road}, city={Shanghai}, postcode={200032},
  country={China}}
\affiliation[2]{organization={MOE Key Laboratory for Biomedical Photonics,
  Wuhan National Laboratory for Optoelectronics, Huazhong University of
  Science and Technology}, addressline={1037 Luoyu Road}, city={Wuhan},
  postcode={430074}, country={China}}
\affiliation[3]{organization={State Key Laboratory of Digital Medical
  Engineering, School of Biomedical Engineering, Hainan University},
  city={Sanya}, postcode={572024}, country={China}}
\affiliation[4]{organization={Laboratory of Image Science and Technology,
  School of Computer Science and Engineering, Southeast University},
  addressline={2 Sipailou}, city={Nanjing}, postcode={210096},
  country={China}}
\cortext[cor1]{Corresponding authors}

\begin{abstract}
Whole-brain cerebrovascular mapping in living mice through an intact skull
remains inaccessible to conventional micro-CT because iodine-enhanced vessels
and calcium-rich bone exhibit overlapping attenuation. Photon-counting
micro-CT provides co-registered total-energy, iodine, and calcium maps, but
this new modality lacks voxel-level annotations and pretrained models fail to
transfer. We present a material-informed image-analysis framework combining
spectral-aware reference construction and foundation-model adaptation. A
multiscale 3D extended Difference-of-Gaussians pipeline gates edge responses
with material maps to generate reviewable candidate masks for case-by-case
manual correction, from which we constructed 11,496 labeled $128^3$ patches
without assuming that full manual whole-brain delineation is a reliable
reference standard. VesselSpec preserves pretrained vascular
representations while accepting three spectral inputs, thereby exposing
bone-vessel separability to the model. The study comprised 10 mice and 14
scans, with animal-disjoint development, whole-volume evaluation, and
longitudinal application cohorts. On two held-out animals, VesselSpec raised
whole-brain Dice from 0.262 and 0.157 under zero-shot transfer to 0.819 and
0.726 and peri-skull Dice from 0.063 and 0.064 to 0.805 and 0.735. It
achieved TubeDice values of 0.712 and 0.608, exceeding the corresponding
values of a supervised two-channel nnU-Net (0.689 and 0.569) despite
comparable mean whole-brain Dice. Six-fold leave-one-animal-out evaluation
yielded Dice $0.745 \pm 0.055$ and TubeDice $0.604 \pm 0.086$.
Topology-preserving skeletonization and graph analysis enabled
feasibility-level longitudinal measurements in one glioma-bearing mouse and one
stroke mouse. To our
knowledge, this is the first voxel-wise, quantifiable whole-brain
cerebrovascular network reconstructed in vivo through an intact skull using
photon-counting micro-CT.
\end{abstract}


\maketitle

\section{Introduction}
\label{sec:introduction}

\begin{figure}[t]
\centering
\includegraphics[width=\columnwidth]{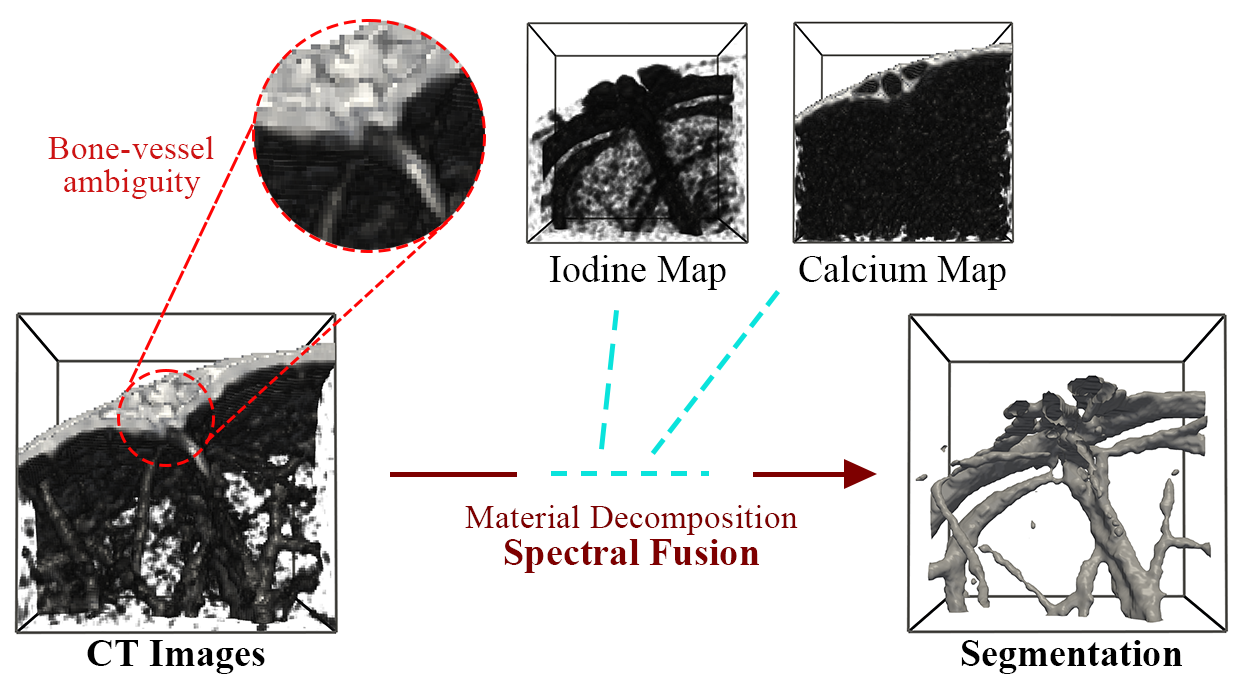}
\caption{Spectral material decomposition enables bone-vessel separation for cerebrovascular segmentation. Conventional micro-CT images suffer from bone-vessel signal ambiguity at skull boundaries (red circle). Micro-PCCT material decomposition produces co-registered iodine and calcium maps, which are fused with the total-energy image via spectral fusion to achieve accurate vascular segmentation.}
\label{fig:overview}
\end{figure}

Extracting the three-dimensional cerebrovascular network from living
mice is central to understanding how brain vessels remodel over time.
Tumor angiogenesis, post-stroke vascular remodeling, and the vascular
response to therapy all evolve over days to weeks and are best
characterized by tracking the same vascular network in the same animal.
This longitudinal setting requires imaging that resolves fine
three-dimensional vessels through an intact skull and yields a
segmentation-ready, quantifiable network for repeated measurement.
High-fidelity whole-brain vascular networks for such studies have come almost exclusively from terminal techniques
such as vascular casting and tissue
clearing~\citep{kirst2020mapping,todorov2020machine}. These yield only a
single time point per animal, so a multi-point remodeling trajectory must
be assembled from separate cohorts, one group sacrificed per time point.
This cross-sectional design multiplies animal cost with the number of
time points and confounds the measured trajectory with interanimal
variability---precisely the variability to which subtle, gradual vascular
remodeling is most sensitive. An intrasubject in vivo design, in which
the same animal is imaged repeatedly through an intact skull, would
replace these cohorts with a single longitudinal trajectory per animal,
but has remained out of reach because no in vivo modality has produced a
whole-brain, segmentation-ready network through bone.

In vivo cerebrovascular imaging proceeds along several parallel routes,
each with distinct strengths. Small-animal MRI offers noninvasive
whole-brain readouts, albeit at limited spatial resolution for fine
vessels~\citep{howles2009mra}. Ultrasound
localization microscopy achieves transcranial super-resolution and rich
hemodynamic readouts by reconstructing microbubble
trajectories~\citep{errico2015ultrafast,hingot2019ulm}.
Contrast-enhanced micro-CT provides high-resolution volumetric imaging of
the vascular structure itself and is a well-established modality for 3D
cerebrovascular imaging in small
animals~\citep{chugh2009measurement,walchli2021hierarchical,starosolski2015ultra}.
This work develops the micro-CT approach, which yields a structural,
segmentation-ready vascular network directly amenable to skeletonization
and graph-based quantification. The open problem for intact-skull network
extraction is the attenuation overlap between vascular contrast and
cranial bone.

This limitation is rooted in detector physics. In conventional
energy-integrating detector micro-CT, iodine- or barium-enhanced vessels
and calcium-rich bone produce overlapping attenuation signals, making
bone-vessel separation at skull-adjacent and skull-base regions
extremely difficult; dual-energy variants offer only limited material
discrimination, hampered by incomplete spectral sampling, noise
amplification, beam hardening, and interscan registration. High-fidelity
cranial vascular mapping has therefore relied on terminal workflows such
as vascular casting, decalcification, or skull
removal~\citep{kirst2020mapping,todorov2020machine}.

The micro-photon-counting CT (Micro-PCCT) system removes this barrier at the
physics level~\citep{flohr2020photon,taguchi2013vision}. By recording individual
photon energies with semiconductor detectors, Micro-PCCT performs
material decomposition that physically separates the vascular contrast
agent (here iodine) from calcium-rich bone according to their distinct
energy-dependent attenuation. A single scan thus yields co-registered
iodine, calcium, and total-energy maps, providing complementary tissue
information unavailable in conventional micro-CT.

This spectral capability alone, however, does not produce a usable
research tool, and two practical barriers remain. First, at the time of the
study no publicly available dataset with voxel-level vessel annotations
existed for this modality, and no task-specific segmentation model was
available for it. To address this gap, the dataset and voxel-level annotations
assembled in this study have been publicly released on Zenodo
(\url{https://zenodo.org/records/24686548}). The openly released
vessel foundation model VesselFM~\citep{wittmann2025vesselfm}, though
pretrained on a diverse collection of 3D vascular datasets, attains a
whole-brain Dice score of only 0.262 and 0.157 under zero-shot inference
on two held-out healthy mice, collapsing to 0.063 and 0.064 in peri-skull
regions (Section~\ref{sec:experiments}); errors concentrate on small
branches, fragmented topology, and the bone-vessel interface. This
failure reflects a modality gap rather than an inherent difficulty of
vascular segmentation: on public synchrotron X-ray microtomography of the mouse
brain (MTNeuro~\citep{quesada2022mtneuro}), the same model reaches a
zero-shot Dice of $0.446 \pm 0.103$, markedly higher than on Micro-PCCT.
Second, a fully manual voxel-wise reference standard is not a reliable alternative in
this modality. The smallest branches approach the partial-volume limit, their
appearance changes markedly with caliber and contrast filling, and residual
noise or bone leakage can be indistinguishable from a vessel in a single
image channel. Consequently, a manual whole-brain trace drawn without
spectral initialization would not define a reproducible target for supervised
learning. A practical framework must construct a reviewable, physically
informed reference standard while adapting to the modality gap.

We present a material-informed image-analysis framework for in vivo whole-brain
cerebrovascular segmentation and quantification in Micro-PCCT---integrating
material-informed reference construction, foundation-model adaptation, and automated
graph-based quantification---from acquisition to longitudinal application. The
central idea is to convert the physical spectral separability between
contrast-enhanced vessels and calcium-rich skull into accurate vessel masks,
topology-preserving skeletons, and graph-based vascular metrics, while
bootstrapping the reference annotations that the new modality lacks.

Three bodies of related work, reviewed in detail in
Section~\ref{sec:related}, frame this design. Deep vessel segmentation
has culminated in foundation models with strong zero-shot
generalization~\citep{wittmann2025vesselfm}, but these models accept
single-channel grayscale input and cannot exploit the complementary
spectral maps that define Micro-PCCT. Interactive and computer-aided
annotation, from live-wire tools and ITK-SNAP~\citep{yushkevich2006user}
to promptable foundation models such as SAM and
SAM2~\citep{kirillov2023sam,ravi2024sam2}, accelerates labeling in
established modalities but relies on appearance cues that degrade
at the bone-vessel interface in spectral CT. Preclinical
vascular quantification pipelines such as VesSAP~\citep{todorov2020machine}
assume ex vivo preparations and have no in vivo, intact-skull
counterpart. To our knowledge, no existing work couples spectral CT physics with annotation
and segmentation for this setting.

In summary, the contributions of this work are twofold:
\begin{enumerate}
\item We introduce a material-informed strategy that uses the co-registered
  total-energy, iodine, and calcium maps both to construct reviewable
  image-derived references and to adapt a pretrained vessel model. Spectral
  edge fusion supplies candidates for case-by-case expert correction, without
  treating unaided whole-brain tracing as a reproducible gold standard;
  VesselSpec preserves pretrained vascular representations while making the
  skull-related confounder explicit to the model.
\item We establish, to our knowledge, the first voxel-wise, quantifiable
  whole-brain cerebrovascular network from in vivo, intact-skull
  photon-counting micro-CT, and evaluate this capability across 10 mice and
  14 scans with animal-disjoint whole-volume testing and leave-one-animal-out
  evaluation. The resulting analysis-ready networks also support
  feasibility-level longitudinal measurements in one glioma-bearing mouse and
  one stroke mouse.
\end{enumerate}

\section{Related Work}
\label{sec:related}

\subsection{Vessel Segmentation and Enhancement}

Classical vessel segmentation relies on intensity thresholding
(Otsu~\citep{otsu1979threshold}), Hessian-based tubular enhancement
(Frangi filter~\citep{frangi1998multiscale}), or region growing, all of which
assume single-channel input and cannot resolve bone-vessel signal overlap.
Deep learning approaches, particularly U-Net variants~\citep{ronneberger2015u}
and nnU-Net~\citep{isensee2021nnu}, substantially improved accuracy.
\citet{wittmann2025vesselfm} recently introduced
VesselFM, a 3D vessel segmentation foundation model pretrained on 23 datasets
with strong zero-shot generalization. VesselFM, however, accepts only single-channel
grayscale input, so its performance collapses at bone-vessel interfaces
(zero-shot Dice below 0.07 in the peri-skull regions of our data).
VesselFM is an openly released foundation model that does not target
cranial Micro-PCCT, so no validated off-the-shelf model is currently available
for this setting. We therefore extend an available foundation model to
multi-channel spectral input (Section~\ref{sec:vesselspec}) to recover
performance in these regions.

Reliable reference labels are also needed, yet no established annotation
protocol exists for intact-skull intracranial Micro-PCCT vasculature. We build
on the eXtended Difference-of-Gaussians (XDoG) filter, originally proposed by
\citet{Winnemoeller2012} for artistic stylization
of 2D images. To our knowledge, no prior work has adapted it for 3D
volumetric vessel enhancement in this setting. We adapt it with five
domain-specific improvements (Section~\ref{sec:xdog}) to generate
spectrally informed candidate masks for case-by-case expert review and
correction. This construction does not presuppose that unaided full-brain
tracing is a reproducible alternative.

\subsection{Preclinical Vascular Quantification}

Quantitative vascular analysis in preclinical models typically combines
skeletonization with morphometric measurements.
\citet{todorov2020machine} established the VesSAP
pipeline for whole-brain quantification from cleared tissue;
\citet{chugh2009measurement} reported reference cerebral
blood volume (CBV) from ex vivo micro-CT casting (5.8$\pm$0.4\%); and
\citet{quintana2019cerebral} built mouse brain vascular
atlases from high-resolution whole-brain micro-CT. Such high-resolution whole-brain networks have
been obtained almost exclusively from ex vivo preparations, which preclude
longitudinal study, whereas in vivo micro-CT angiography has not yet produced
whole-brain, segmentation-ready networks through an intact skull. This work
constructs such a network from micro-CT without decalcification or skull
removal and combines it with skeletonization and longitudinal graph-based
quantification.

\section{Materials and Imaging}
\label{sec:materials}

\subsection{Micro-PCCT System and Acquisition Protocol}

All imaging was performed on a custom-built micro-photon-counting CT
(Micro-PCCT) system~\citep{zhouenze2025,zhou2025stepc}
with cone-beam geometry, a microfocus X-ray source (40--90~kVp,
10--50~$\mu$A), and a cadmium telluride (CdTe) semiconductor
photon-counting detector. Unlike conventional energy-integrating detectors,
the CdTe detector registers individual photon energies and sorts them into
energy bins via dual thresholds, yielding Low-Bin and High-Bin images
alongside the Total (sum) image from a single helical scan.

Acquisition used 80~kVp, 30~$\mu$A, 2160 projections, a helical pitch of
0.5, and a scan time of $\sim$15~min, yielding 23~$\mu$m isotropic
voxels. Animals were anesthetized with isoflurane (1.5--2.0\%,
1~L/min O$_2$) and head-fixed in a live-animal scanning chamber with
temperature maintenance. All animals were male C57BL/6J mice weighing
20--30~g. All procedures were approved by the institutional
animal ethics committee.

\subsection{Material Decomposition}

The dual-energy-bin images enable image-domain two-material
decomposition~\citep{xie2020roi}. For each voxel $\mathbf{r}$, the linear
attenuation coefficients in the two bins are modeled as
\begin{equation}
\begin{bmatrix} \mu_L(\mathbf{r}) \\ \mu_H(\mathbf{r}) \end{bmatrix}
= \mathbf{M}
\begin{bmatrix} \rho_1(\mathbf{r}) \\ \rho_2(\mathbf{r}) \end{bmatrix},
\end{equation}
where $\mathbf{M}$ is the decomposition matrix calibrated from phantom
measurements (iodine solutions and CaCl$_2$ of known concentrations), and
$\rho_1,\rho_2$ are the equivalent densities of the two basis materials
(iodine and calcium, the latter as hydroxyapatite-equivalent density).
Matrix inversion yields the iodine map
(vascular contrast) and calcium map (bone). The three resulting maps, Total,
Iodine, and Calcium, are spatially registered and carry complementary tissue
information: the Total map contains mixed signals, the Iodine map isolates
contrast-enhanced vessels with suppressed bone, and the Calcium map highlights
skeletal structures.

The material decomposition followed previously published
work~\citep{zhouenze2025} and served as the imaging foundation; the
present framework builds on its spectral maps rather than on the
decomposition itself. The two basis materials are the vascular contrast
agent and calcium, with agent-specific phantom calibration. The choice of
contrast-agent basis follows the injected agent: an iodine-based agent in
most experiments of this work, and a barium-based agent for the
barium-enhanced animals, in which case the contrast-agent channel is the
Ba map. For brevity, the resulting contrast-agent density map is referred
to as the Iodine map throughout this paper; all processing and conclusions
apply to the contrast-agent channel irrespective of the agent. The
framework summarized in Fig.~\ref{fig:pipeline} converts these spectral
images into segmentation masks, topology-preserved skeletons, and
quantitative vascular metrics.

\subsection{Dataset}

\begin{table}[t]
\centering
\caption{Animal cohorts used in this study. Animals are reported
anonymously; cohorts are disjoint at the animal level.}
\label{tab:cohort}
\small
\setlength{\tabcolsep}{3pt}
\begin{tabular}{llp{3.5cm}}
\toprule
\textbf{Cohort} & \textbf{Animals} & \textbf{Use} \\
\midrule
Development & 6 animals & Training and validation \\
Held-out & 2 animals & Evaluation \\
Application & 1 animal & Glioma study \\
Application & 1 animal & Stroke study \\
\bottomrule
\end{tabular}
\end{table}

The study uses disjoint cohorts of mice, separated at the animal level
(Table~\ref{tab:cohort}), so that no animal contributes to both
vessel-segmentation training and evaluation. The development cohort
comprises six mice imaged with
iodinated and barium-based vascular contrast agents, covering both
intracranial and skull-adjacent vessel regions; all training and validation
patches were drawn exclusively from these animals. Two additional healthy
mice were held out entirely from vessel-model development and used for
whole-volume segmentation evaluation,
including one barium-enhanced animal whose contrast-agent channel is the
Ba map. The application cohort comprises two further mice, reserved solely for
longitudinal application demonstrations and imaged in vivo in GL261 glioma and
photothrombotic stroke models. These animals were reserved exclusively for
longitudinal analysis and were never used in segmentation training or
tuning. For this application cohort, reference vessel annotations were also produced
by the XDoG spectral-edge fusion pipeline followed by manual correction
(Section~\ref{sec:xdog}); the manual correction was performed case by case
with independent review, without reference to the outputs of the
vessel-segmentation model being evaluated. An inclusion criterion of adequate
contrast-agent filling was applied uniformly across all cohorts as an
acquisition-quality gate before segmentation, rather than as a selection based
on segmentation outcomes; its
effect on the reported results is discussed in
Section~\ref{sec:discussion}. The imaging dataset and corresponding
voxel-level vessel annotations from this study are publicly available on
Zenodo (\url{https://zenodo.org/records/24686548}).

\section{Methods}
\label{sec:methods}

\begin{figure*}[t]
\centering
\includegraphics[width=\textwidth]{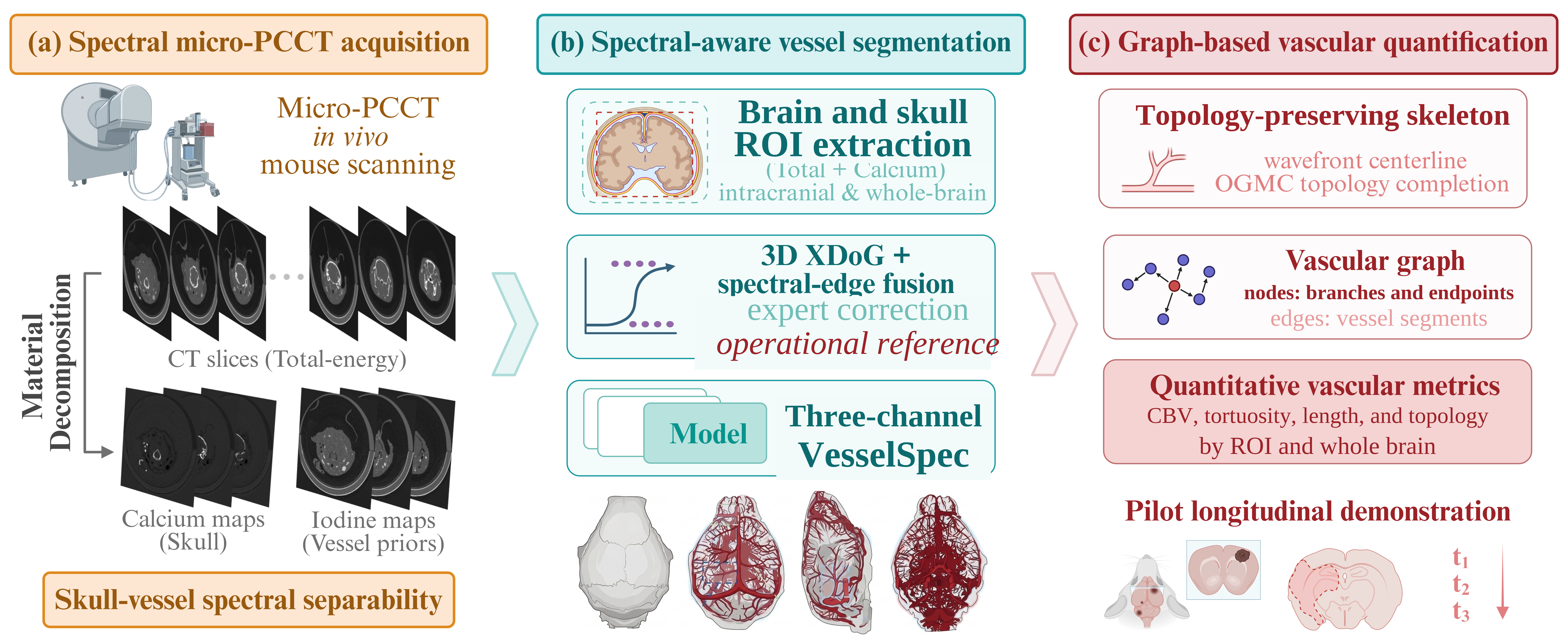}
\caption{Overview of the proposed Micro-PCCT cerebrovascular analysis framework. (a)~In vivo spectral Micro-PCCT acquisition produces co-registered total-energy, iodine, and calcium maps through material decomposition, providing skull-vessel spectral separability. (b)~The spectral maps are converted into vessel segmentations through brain and skull ROI extraction, 3D XDoG-based spectral-edge fusion followed by case-by-case expert review for reference construction, and channel-preserving foundation-model adaptation using the spectral material channels. (c)~The resulting masks are further transformed into topology-preserved skeletons and vascular graphs, enabling whole-brain and ROI-wise quantitative vascular metrics and intrasubject longitudinal analysis.}
\label{fig:pipeline}
\end{figure*}

As illustrated in Fig.~\ref{fig:pipeline}, the framework proceeds in three
stages: material decomposition provides co-registered spectral maps; these
maps drive spectral-aware reference annotation and the adaptation of a
multi-channel segmentation model; and the vessel masks are converted into
skeleton graphs for morphometric and topological quantification. The
following subsections describe each stage in turn.

\subsection{Brain and Skull ROI Extraction}
\label{sec:preseg}

Accurate vessel segmentation first requires isolating the intracranial
region and the full brain and skull from the background. We train a PreSeg-2.5D model, a
dual-branch U-Net with a ResNet34~\citep{he2016deep} encoder, to segment
the intracranial region and the full brain (including skull)
simultaneously.

The model takes a 6-channel input: three consecutive axial slices
(current~$\pm$1) from both the total-energy map and the calcium map. This
2.5D design introduces inter-slice context and retains the efficiency of
2D convolutions on $512\!\times\!512$ slices. The calcium map provides high
bone contrast complementary to the total-energy map, which aids precise
skull boundary localization. Two independent decoder heads output the
intracranial mask $\mathcal{M}_{\mathrm{intra}}$ and the full-brain mask
$\mathcal{M}_{\mathrm{brain}}$.

The first convolutional layer is expanded from 3 to 6 channels, with
ImageNet-pretrained weights duplicated and scaled by 0.5 per modality.
Training uses a combined Dice and binary cross-entropy loss
($w_{\mathrm{dice}}\!=\!w_{\mathrm{bce}}\!=\!0.5$), with equal weighting of
the two branches. The dedicated ROI-localization set comprises all 7,942
available annotated axial slices from nine imaging cases: 4,969 slices from
seven cases were used for training and 2,973 slices from two cases for
validation; no independent PreSeg test set was claimed. Because this legacy
ROI set may reuse acquisitions represented in the main study, it is not
counted as an additional animal cohort. It contains only coarse brain and
skull labels, not vessel annotations. Training used AdamW (learning rate
$10^{-4}$) with cosine annealing. This auxiliary model is used only to obtain
coarse intracranial and skull ROIs; it is not part of the vessel-segmentation
training or model comparison, and its validation result is not treated as
evidence of vessel-segmentation generalization. On the
validation set, PreSeg-2.5D reaches Dice coefficients of 0.9124
(intracranial) and 0.9102 (skull), providing reliable spatial constraints
for subsequent vessel segmentation.

\subsection{Spectral-Aware Reference Construction With 3D XDoG}
\label{sec:xdog}

\begin{figure*}[t]
\centering
\includegraphics[width=0.95\textwidth]{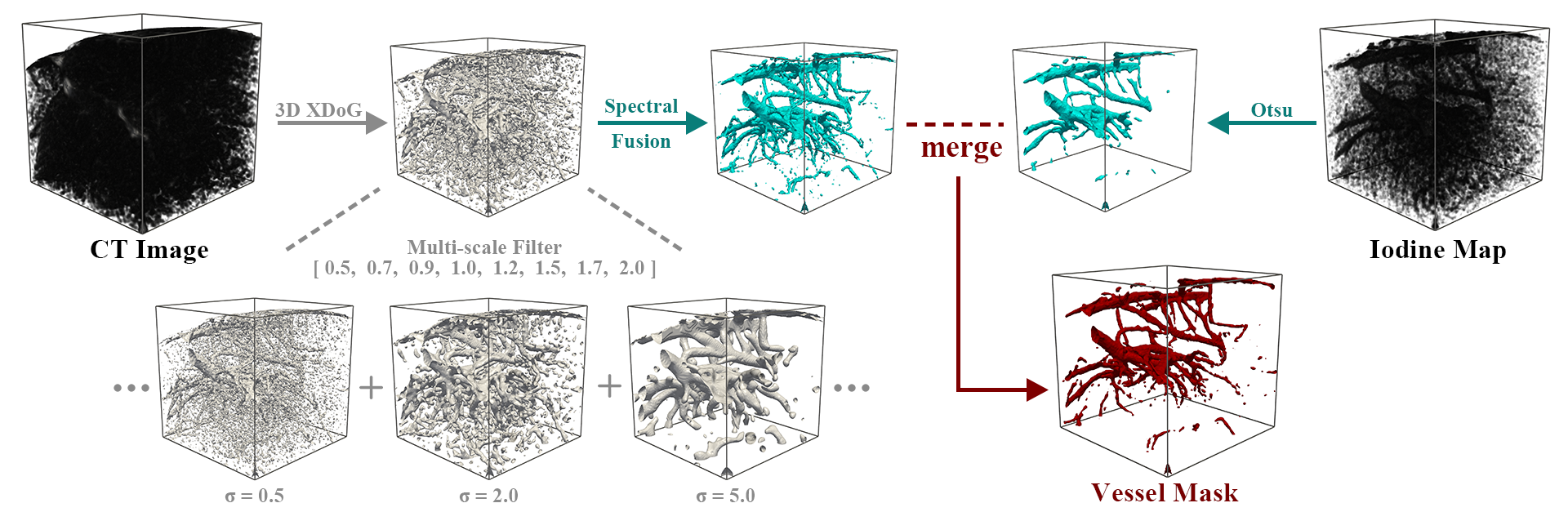}
\caption{Illustration of the 3D XDoG vessel enhancement and spectral-edge fusion pipeline. A Micro-PCCT total-energy image is first processed by multi-scale 3D XDoG filtering using seven voxel-scale settings ($\sigma=0.5$--$1.7$). The fused XDoG responses are combined with the iodine map via spectral fusion, and then merged with the large-vessel mask obtained by Otsu thresholding of the iodine map to produce the final vessel mask.}
\label{fig:xdog}
\end{figure*}

The eXtended Difference-of-Gaussians (XDoG) filter was originally proposed
by \citet{Winnemoeller2012} for artistic
stylization of 2D images. We adapt XDoG to 3D medical vessel enhancement
with five key improvements and combine it with spectral information from
Micro-PCCT to construct initial vessel annotations. Every candidate mask was
reviewed case by case and manually corrected in ITK-SNAP before acceptance
as a reference annotation. This process uses information jointly available
in the spectral maps; it does not assume that a reproducible, vessel-by-vessel
whole-brain trace can be obtained by visually inspecting a single channel.

\subsubsection{XDoG Fundamentals}
The Difference-of-Gaussians (DoG) approximates the normalized Laplacian:
\begin{equation}
D_{\sigma,k}(\mathbf{x}) = G_\sigma(\mathbf{x}) - G_{k\sigma}(\mathbf{x})
\approx -(k-1)\sigma^2 \nabla^2 G_\sigma
\end{equation}
where $G_\sigma$ is a Gaussian kernel with standard deviation $\sigma$ and
$k=1.6$ is the scale factor. XDoG extends DoG with an edge emphasis
parameter $p$:
\begin{equation}
S_{\sigma,k,p}(\mathbf{x}) = (1+p)\cdot G_\sigma(\mathbf{x})
  - p\cdot G_{k\sigma}(\mathbf{x})
\end{equation}
followed by a soft threshold function:
\begin{equation}
T_{\epsilon,\phi}(u) =
\begin{cases}
1, & u \geq \epsilon \\
1 + \tanh(\phi\cdot(u-\epsilon)), & u < \epsilon
\end{cases}
\end{equation}
yielding the complete XDoG response
$\mathrm{XDoG}(I) = T_{\epsilon,\phi}(S_{\sigma,k,p}*I)$.

The standard XDoG requires five adaptations for volumetric vessel data,
described next.

\subsubsection{Five Improvements for 3D Vessel Enhancement}

\textbf{(1) Multi-scale fusion.}
Cerebral vessels span diameters from $\sim$23~$\mu$m (arterioles) to
$>$120~$\mu$m (major arteries). We compute XDoG responses at seven scales
$\sigma\in\{0.5, 0.7, 0.9, 1.0, 1.2, 1.5, 1.7\}$ voxels (23~$\mu$m
isotropic) and fuse via maximum projection:
\begin{equation}
R_{\mathrm{fused}} = \max_{i\in\{1,\ldots,n\}} R_i
\end{equation}

\textbf{(2) Distance-transform boundary suppression.}
The brain ROI boundary produces strong intensity gradients that XDoG
misidentifies as vessel edges. We compute a Euclidean distance field
$d(\mathbf{x})$ from the intracranial mask boundary and apply a piecewise
linear weight:
\begin{equation}
w_{\mathrm{edge}}(\mathbf{x}) = \mathrm{clamp}\!\left(
  \frac{d(\mathbf{x})-d_{\mathrm{hard}}}{d_{\mathrm{soft}}},\;0,\;1\right)
\end{equation}
where $d_{\mathrm{hard}}$ is the hard suppression distance and
$d_{\mathrm{soft}}$ is the transition width. The XDoG response is
element-wise multiplied by this weight map.

\textbf{(3) Separable 3D convolution.}
We exploit the separability of Gaussian kernels to decompose 3D convolution
into three sequential 1D passes along each axis, reducing per-voxel
complexity from $O(r^3)$ to $O(r)$. For large volumes
($512\!\times\!512\!\times\!400$), we further employ GPU-based block
processing with Hann-window blending at block boundaries.

\textbf{(4) Masked normalized convolution.}
Standard Gaussian smoothing within an irregular ROI leaks background signal
into foreground voxels near the boundary. We replace standard convolution
with masked normalized convolution:
\begin{equation}
\tilde{I}(\mathbf{x}) = \frac{(G_\sigma*(I\cdot M))(\mathbf{x})}
  {(G_\sigma*M)(\mathbf{x})+\epsilon}
\end{equation}
where $M$ is the binary ROI mask. This ensures only foreground voxels
contribute to the weighted average.

\textbf{(5) Adaptive quantile thresholding.}
Fixed thresholds fail across subjects with varying contrast agent
concentrations. We estimate the threshold from the response distribution
within the core region (where $w_{\mathrm{edge}}=1$):
\begin{equation}
\epsilon = \mathrm{Quantile}\!\left(
  \{(S_{\sigma,k,p}*I)(\mathbf{x}):\mathbf{x}\in\mathrm{core}\},\;q\right)
\end{equation}
with $q=0.70$, retaining the top 30\% of responses as vessel candidates.

\subsubsection{Spectral-Edge Fusion}
After multi-scale XDoG filtering, we combine the edge response with
spectral channels from material decomposition to produce a fused vessel
confidence score:
\begin{equation}
S_{\mathrm{fused}} = \lambda_1\cdot E_{\mathrm{xdog}}\cdot I_{\mathrm{iodine}}
  + \lambda_2\cdot E_{\mathrm{xdog}}\cdot\tilde{I}_{\mathrm{total}}
  + \lambda_3\cdot\tilde{I}_{\mathrm{total}}
\label{eq:spectral-fusion}
\end{equation}
where $E_{\mathrm{xdog}}$ is the boundary-suppressed multi-scale XDoG
response, $I_{\mathrm{iodine}}$ is the normalized iodine map,
$\tilde{I}_{\mathrm{total}}$ is the gamma-corrected ($\gamma\!=\!0.75$)
total-energy map, and
$\bm{\lambda}=[\lambda_1,\lambda_2,\lambda_3]^T=[2.5,1.5,1.0]^T$. The first
term is the most discriminative: it requires both an XDoG edge response
\emph{and} iodine signal, effectively rejecting skull edges that lack
contrast agent. Large vessels are separately extracted by thresholding
the smoothed iodine map at the 95th percentile.

\subsubsection{Connected-Component Refinement}
The fused score map is binarized via adaptive quantile thresholding,
then refined through 3D connected-component analysis. Each component is
evaluated by two criteria: (i)~PCA elongation ratio
$\eta=\sqrt{\lambda_1/(\lambda_3+\epsilon)}$, where $\lambda_1,\lambda_3$
are the largest and smallest eigenvalues of the component's coordinate
covariance matrix (threshold $\eta_{\min}=2.0$); and (ii)~Lee skeleton
length $L$ (minimum skeleton voxel count). Components failing either
criterion are discarded as non-tubular noise.

\subsection{Multi-Channel Foundation Model Adaptation}
\label{sec:vesselspec}

The material maps isolate contrast-enhanced vasculature and bone from the
mixed total-energy signal, a physical prior unavailable in conventional
single-energy micro-CT.
We exploit this prior by adapting VesselFM~\citep{wittmann2025vesselfm}, a 3D
vessel segmentation foundation model pretrained on 23 public datasets and
500,000 synthetic pairs, from single-channel to multi-channel spectral
input; we refer to the resulting model as VesselSpec. Two configurations
are studied: a two-channel variant (Total$+$Iodine) and a three-channel
variant (Total$+$Iodine$+$Calcium), the latter being our main model. The
design is
deliberately parsimonious: rather than adding task-specific layers to infer
vessels from ambiguous single-channel attenuation, we expose the physically
meaningful spectral channels directly to the pretrained vessel
representation.

\subsubsection{Channel Preservation Strategy}
Naively expanding the input layer can disrupt pretrained spatial features,
whereas averaging channels discards spectral discriminability. We propose
a channel-preserving strategy that inherits pretrained knowledge and
progressively learns spectral features. Let
$\mathbf{W}_{\mathrm{pre}}\!\in\!\mathbb{R}^{C_{\mathrm{out}}\times 1
\times 3\times 3\times 3}$ be the pretrained first-layer weights. The
expanded weights $\mathbf{W}_{\mathrm{new}}\!\in\!\mathbb{R}^{C_{\mathrm{out}}
\times C_{\mathrm{in}}\times 3\times 3\times 3}$ are initialized as:
\begin{equation}
\mathbf{W}_{\mathrm{new}}[:,i,:,:,:] =
\begin{cases}
\mathbf{W}_{\mathrm{pre}}[:,0,:,:,:], & i=0 \\
\bm{\epsilon}_i,\;\epsilon_i\sim\mathcal{N}(0,0.01), & i\geq 1
\end{cases}
\end{equation}
Channel~0 (Total) directly copies pretrained weights, preserving the
model's grayscale vessel segmentation capability. The additional spectral
channels (Iodine and Calcium in the three-channel variant)
start near zero, so the model initially behaves like single-channel
VesselFM and gradually learns to leverage spectral contrast through
fine-tuning gradients.

\subsubsection{Training}
Each channel is independently normalized to the 1st--99th percentile
range before concatenation. The model is fine-tuned on $128^3$-voxel
training patches drawn exclusively from the six development-cohort animals
(11,496 labeled patches in total, partitioned at the patch level into
training and validation sets) using
Dice$+$cross-entropy loss
($\lambda_{\mathrm{dice}}\!=\!0.9$, $\lambda_{\mathrm{ce}}\!=\!0.1$),
AdamW optimizer (learning rate $10^{-4}$, weight decay 0.1), cosine
annealing to $10^{-7}$, batch size 8, and bf16 mixed precision on a single
NVIDIA A100 80GB GPU. Models are trained under a fixed budget of up to
three epochs; the effect of the training budget (one compared with three
epochs) is reported explicitly in Section~\ref{sec:seg-results}.
The checkpoint with the best validation Dice is
retained. Inference uses sliding-window processing ($128^3$
window, stride 64, Gaussian-weighted overlap blending, threshold 0.62);
for the main model we additionally report test-time augmentation (TTA).

\subsection{Topology-Preserving Skeletonization and Quantification}
\label{sec:skeleton}

\begin{figure}[tb]
\centering
\includegraphics[width=\columnwidth]{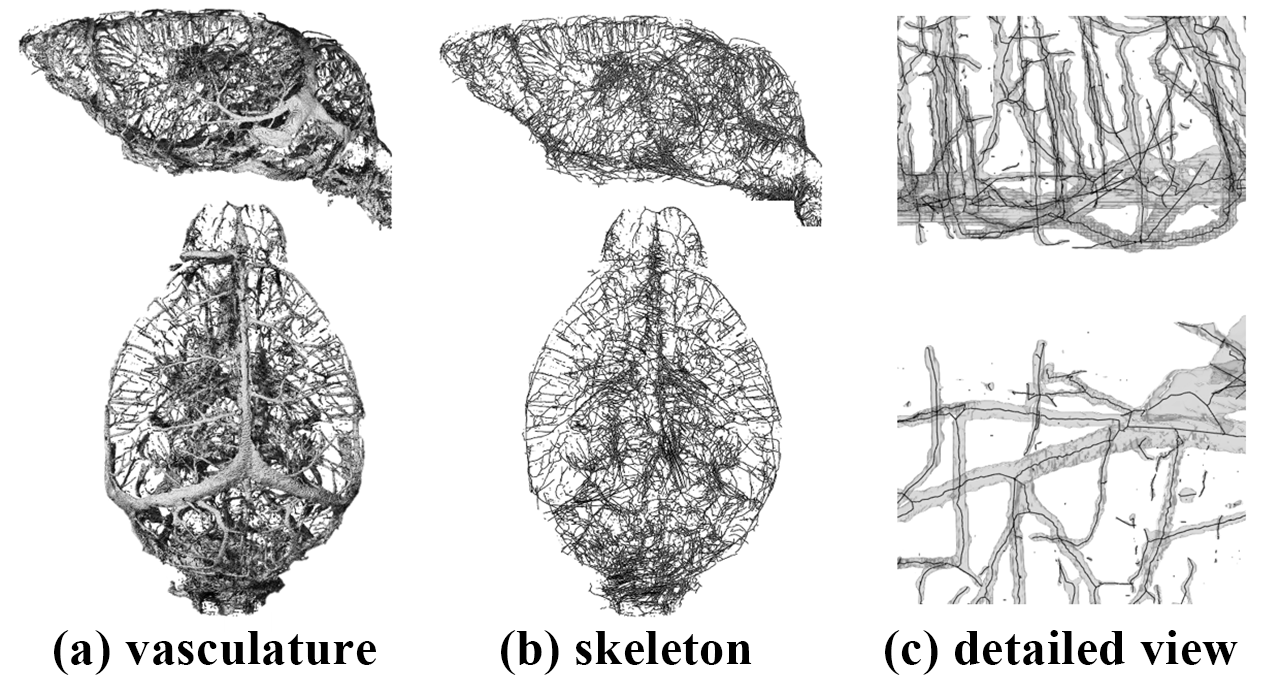}
\caption{Visualization of vascular skeletonization. (a)~Segmented vasculature surface. (b)~Extracted centerline skeleton. (c)~Detailed views showing that the skeleton faithfully follows the vessel geometry and preserves branching topology.}
\label{fig:skeleton}
\end{figure}

Segmentation masks represent voxel-level vessel occupancy but cannot
directly support topological or morphometric analysis. We convert binary
masks into graph-based skeleton representations through three steps: surface
reconstruction, wavefront skeleton extraction, and OGMC-based gap filling.

\subsubsection{Surface Reconstruction}
Given a binary vessel mask $\mathcal{M}\in\{0,1\}^{D\times H\times W}$,
we compute the signed distance field (SDF):
\begin{equation}
\Phi(\mathbf{x}) =
\begin{cases}
-d(\mathbf{x},\partial\mathcal{M}), & \mathbf{x}\in\mathcal{M} \\
+d(\mathbf{x},\partial\mathcal{M}), & \mathbf{x}\notin\mathcal{M}
\end{cases}
\end{equation}
where $d(\mathbf{x},\partial\mathcal{M})$ is the Euclidean distance to
the nearest boundary voxel. The SDF is smoothed with a Gaussian kernel
($\sigma_{\mathrm{vox}}=2$, corresponding to 46~$\mu$m) to suppress
staircase aliasing, then the zero level set is extracted via the Marching
Cubes algorithm~\citep{lorensen1987marching} to produce a triangular mesh
$\mathcal{S}=(V,F)$.

\subsubsection{Wavefront Skeleton Extraction}
We adopt the mesh contraction method of \citet{au2008skeleton},
which iteratively applies Laplacian contraction with local volume constraints
to collapse the surface mesh toward its medial axis. The contracted mesh
is converted to a skeleton graph $\mathcal{G}=(V,E)$ where each vertex
carries spatial coordinates $\mathbf{v}_i$ and a local radius
$r_i=\min_{\mathbf{p}\in\partial\mathcal{M}}\|\mathbf{v}_i-\mathbf{p}\|$.
The wavefront step size is set to $\rho=5$, balancing smoothness and
branch preservation.

\subsubsection{OGMC-Based Topology Completion}
Due to segmentation noise, partial volume effects, and uneven contrast
agent filling, extracted skeletons contain fractures that split continuous
vessels into isolated connected components. We adapt the OGMC (Optimal
Geometric Matching Connection) algorithm~\citep{zhu2025edge} from
the voxel domain to the skeleton graph domain.

For each degree-1 vertex (endpoint) $p$, we estimate the local tangent
direction $\mathbf{t}_p$ via PCA on $h$ neighboring skeleton vertices.
Candidate connection pairs $(p,q)$ across different connected components
are scored using the Topology Feature Descriptor (TFD):
\begin{equation}
\mathrm{TFD}(p,q) = \min_{s\in\{-1,1\}}\!\left[
  (1-s\cdot\cos\theta_{pq})
  + \tanh\!\left(\frac{d_{pq}}{\bar{r}_{pq}}\right)\right]
\end{equation}
where $\theta_{pq}$ is the angle between tangent directions,
$d_{pq}=\|\mathbf{v}_p-\mathbf{v}_q\|$ is the Euclidean distance, and
$\bar{r}_{pq}=(r_p+r_q)/2$ is the mean radius. Candidates are filtered
by multi-level constraints: absolute distance $d_{pq}<d_{\max}$ (10~mm),
distance-to-radius ratio $d_{pq}/\bar{r}_{pq}<\rho_{\max}$ (40),
radius ratio $\min(r_p,r_q)/\max(r_p,r_q)>\eta_{\min}$ (0.8), and
TFD below threshold $\tau_{\mathrm{TFD}}$. Surviving pairs are ranked
by proxy score:
\begin{equation}
\mathrm{Score}(p,q) = \cos\theta_{pq}
  - \lambda\cdot\frac{d_{pq}}{\bar{r}_{pq}}
\end{equation}
with $\lambda=0.1$, and greedily connected (each endpoint used at most
once). The quantitative effect of topology completion is reported in
Section~\ref{sec:skel-results}.

The completed graph supports 80 quantitative descriptors: 27 topological
measures (including component, endpoint, branch, and cycle statistics), 20
geometric measures (including length, radius, diameter, tortuosity, and
volume), and 33 atlas-region vascular summaries. Representative descriptors
used in the longitudinal demonstrations are reported in
Tables~\ref{tab:glioma} and~\ref{tab:stroke}; the complete metric definitions
and implementation are provided in the released analysis code.

\section{Experiments and Results}
\label{sec:experiments}

\subsection{Evaluation Protocol}
\label{sec:evaluation-protocol}

Model optimization was patch-based, whereas final performance was evaluated
on reconstructed whole-volume predictions. The split was defined at the animal
level: patches for training and validation were drawn
exclusively from the six development-cohort mice, and the whole volumes used
for volume-level evaluation came from two held-out healthy mice not
represented in any training patch, so that no animal contributed to both
training and evaluation.
Annotated Micro-PCCT scans from the development cohort were cropped into
overlapping $128^3$ patches (stride 64), yielding 11,496 labeled patches
partitioned into training and validation sets.
\textbf{Reference standard.}
All reference annotations---for training and evaluation alike---were
initialized by the semi-automatic 3D XDoG spectral-edge fusion pipeline
(Section~\ref{sec:xdog}), then reviewed case by case and manually corrected
in ITK-SNAP before final approval. The evaluated model outputs were not used
during this review. These manually approved masks serve as the operational
reference standard for the reported metrics; as with any image-derived
reference, residual systematic annotation error cannot be excluded. The
implications of this shared annotation source are examined in
Section~\ref{sec:discussion}. We do not
treat a wholly manual trace without spectral initialization as an alternative
gold standard: at the available resolution, the smallest branches have
inconsistent visibility and cannot be delineated reproducibly from a single
image channel.

Unless otherwise stated, all pipeline hyperparameters (the spectral-fusion
weights $\bm{\lambda}$, the XDoG quantile $q$, the elongation and
skeleton-length thresholds, and the OGMC connection constraints) were set
on the development cohort and held fixed for all held-out and application
evaluations; no hyperparameter was tuned on the held-out or application
animals.

All models were fine-tuned with batch size 8 in bf16 mixed precision under
a budget of up to three epochs; one-epoch and three-epoch checkpoints are
reported separately where relevant.
At inference, the trained model was applied to whole
Micro-PCCT head volumes using sliding-window inference with Gaussian overlap
blending, and Dice, clDice (centerline Dice~\citep{shit2021cldice}), and
TubeDice~\citep{wittmann2026vesselfmct}---a topology-sensitive metric that
weights each voxel by the inverse local cross-sectional area of the
reference vessel, so that thin, topologically vulnerable branches
contribute comparably to thick trunks---were computed over the
reconstructed whole-brain volume and over the peri-skull region.
All held-out metrics were computed at the native 23~$\mu$m isotropic
resolution over the complete reconstructed 3D field of view; patch-wise
sliding-window inference was used only to manage memory and did not crop or
downsample the evaluated volumes.
The peri-skull region is defined as the set difference
$\mathcal{M}_{\mathrm{brain}} \setminus \mathcal{M}_{\mathrm{intra}}$:
voxels within the full-brain mask but outside the inwardly contracted
intracranial mask, capturing the skull layer and the peri-cranial vessel
segments that traverse it and are subject to the most severe bone-vessel
signal overlap. The PreSeg ROI model was trained
separately for spatial constraint extraction.

Specifically, with reference labels $y_i$, predictions $\hat y_i$, and
TubeDice weights $w_i$ derived from the reference centerline radius, we
use
\begin{equation}
\mathrm{TubeDice}=\frac{2\sum_i w_i\hat y_i y_i}
{\sum_i w_i(\hat y_i+y_i)}.
\end{equation}
The weights are inverse estimated cross-sectional areas, with the boundary
false-positive penalty set to $d_{\mathrm{FPP}}=4$ voxels and scale
$\alpha_w=1$, following the published implementation~\citep{wittmann2026vesselfmct}.
To complement the two held-out animals, we additionally ran a six-fold
leave-one-animal-out (LOAO) evaluation over the six development mice under
a one-epoch budget, reporting the mean and standard deviation across folds.
The two application-cohort mice were reserved
exclusively for intrasubject longitudinal validation and were not used
for segmentation training or tuning. Because the development cohort is small
(six mice), the held-out evaluation comprises two animals, and each disease
application includes one mouse,
the segmentation and longitudinal results reported below are methods-level
and feasibility-level evidence rather than population estimates. No
inferential statistical tests were performed because the number of independent
animals was insufficient; comparisons are descriptive and reported at the
animal or fold level. Per-region
and per-animal sample sizes are stated with each result, and the implication
for the scope of the conclusions is discussed in
Section~\ref{sec:discussion}.

\subsection{Segmentation Performance on Held-Out Animals}
\label{sec:seg-results}

\begin{table*}[t]
\centering
\caption{Whole-volume segmentation performance on the two held-out
healthy mice (A and B), over the whole-brain (WB) and peri-skull (PS)
regions, in Dice and clDice. All fine-tuned models share the same
animal-level split, batch size, and training budget; ``1-epoch'' and
``3-epoch'' denote the training budgets. The TTA row adds test-time augmentation
to the main model (VesselSpec-3ch, 3ep) and is excluded from
best-per-column comparison. Best value per column in bold.}
\label{tab:main-results}
\small
\setlength{\tabcolsep}{3pt}
\begin{tabular}{llcccccccc}
\toprule
& & \multicolumn{2}{c}{\textbf{WB Dice}} & \multicolumn{2}{c}{\textbf{WB clDice}} & \multicolumn{2}{c}{\textbf{PS Dice}} & \multicolumn{2}{c}{\textbf{PS clDice}} \\
\cmidrule(lr){3-4}\cmidrule(lr){5-6}\cmidrule(lr){7-8}\cmidrule(lr){9-10}
\textbf{Method} & \textbf{Input} & A & B & A & B & A & B & A & B \\
\midrule
VesselFM zero-shot & Total (1ch) & 0.262 & 0.157 & 0.254 & 0.145 & 0.063 & 0.064 & 0.073 & 0.066 \\
\midrule
FT-Total (1ep) & Total (1ch) & 0.706 & 0.587 & 0.681 & 0.570 & 0.632 & 0.476 & 0.625 & 0.472 \\
FT-Total (3ep) & Total (1ch) & 0.721 & 0.613 & 0.692 & 0.600 & 0.609 & 0.487 & 0.606 & 0.478 \\
FT-Iodine (1ep) & Iodine (1ch) & 0.695 & 0.636 & 0.698 & 0.659 & 0.657 & 0.636 & 0.662 & 0.651 \\
FT-Iodine (3ep) & Iodine (1ch) & 0.748 & 0.671 & 0.718 & 0.685 & 0.728 & 0.670 & 0.690 & 0.688 \\
\midrule
VesselSpec-2ch (1ep) & Total+Iod & 0.669 & 0.482 & 0.631 & 0.478 & 0.558 & 0.273 & 0.563 & 0.307 \\
VesselSpec-2ch (3ep) & Total+Iod & 0.599 & 0.389 & 0.569 & 0.376 & 0.430 & 0.112 & 0.444 & 0.133 \\
VesselSpec-3ch (1ep) & Total+Iod+Ca & 0.829 & 0.694 & 0.778 & 0.694 & 0.860 & 0.661 & 0.850 & 0.679 \\
VesselSpec-3ch (3ep) & Total+Iod+Ca & 0.819 & 0.726 & 0.790 & 0.745 & 0.805 & \textbf{0.735} & 0.772 & 0.761 \\
VesselSpec-3ch (3ep+TTA) & Total+Iod+Ca & 0.831 & 0.729 & 0.799 & 0.747 & 0.818 & 0.734 & 0.782 & 0.763 \\
\midrule
2ch from scratch & Total+Iod & 0.301 & 0.151 & 0.240 & 0.125 & 0.183 & 0.066 & 0.150 & 0.060 \\
3ch from scratch & Total+Iod+Ca & 0.654 & 0.454 & 0.567 & 0.394 & 0.596 & 0.358 & 0.520 & 0.317 \\
\midrule
nnU-Net (2ch) & Total+Iod & \textbf{0.858} & 0.704 & \textbf{0.807} & 0.710 & \textbf{0.885} & 0.697 & \textbf{0.878} & 0.713 \\
nnU-Net (3ch) & Total+Iod+Ca & 0.782 & \textbf{0.731} & 0.759 & \textbf{0.759} & 0.728 & 0.731 & 0.734 & \textbf{0.774} \\
\bottomrule
\end{tabular}
\end{table*}

Table~\ref{tab:main-results} summarizes whole-volume segmentation
performance on the two held-out healthy mice and reveals three key findings.

First, the pretrained foundation model does not transfer zero-shot to this
modality: VesselFM zero-shot reaches whole-brain Dice values of only 0.262 and
0.157 and collapses to peri-skull Dice values of 0.063 and 0.064, where bone-vessel signal overlap
is most severe. Fine-tuning a single-channel variant recovers much of the gap
(FT-Total, up to 0.721 and 0.613 whole-brain; FT-Iodine, up to 0.748 and
0.671),
confirming that domain adaptation, not architecture, is the first-order
factor.

Second, among the spectral channels, the calcium (HAP) map is the decisive
addition in peri-skull regions. At the one-epoch budget, adding the calcium
channel (VesselSpec-3ch) raises peri-skull Dice from 0.558 and 0.273
(VesselSpec-2ch) to 0.860 and 0.661, and whole-brain Dice from 0.669 and
0.482 to 0.829 and 0.694. The iodine channel alone, by contrast, yields
limited and
unstable gains: VesselSpec-2ch does not outperform single-channel FT-Iodine
and overfits markedly with longer training, collapsing from one to three
epochs (whole-brain 0.669$\to$0.599 and peri-skull 0.273$\to$0.112 on the
respective animals), whereas VesselSpec-3ch remains stable across budgets.
This overfitting of the two-channel variant against the stability of the
three-channel variant is a consistent pattern across the held-out animals.

Third, pretrained initialization provides substantial performance gains in this
small-data regime: the same architectures trained from
scratch reach only 0.301 and 0.151 (2ch) and 0.654 and 0.454 (3ch)
whole-brain,
roughly one-third to four-fifths of their fine-tuned counterparts,
confirming the value of the channel-preserving initialization.

Against a fully supervised nnU-Net trained on the same split, the main
model (VesselSpec-3ch, 3ep; whole-brain 0.819 and 0.726, peri-skull
0.805 and 0.735) is comparable in Dice to the stronger nnU-Net(2ch) baseline
(0.858 and 0.704, peri-skull 0.885 and 0.697), with the per-animal ranking
differing between animals. Test-time augmentation brings the
main model to 0.831 and 0.729 whole-brain and 0.818 and 0.734 peri-skull,
with clDice 0.799 and 0.747. As shown below, the advantage of the proposed
model
becomes clear in topological fidelity rather than voxel overlap.

\begin{figure*}[t]
\centering
\includegraphics[width=\textwidth]{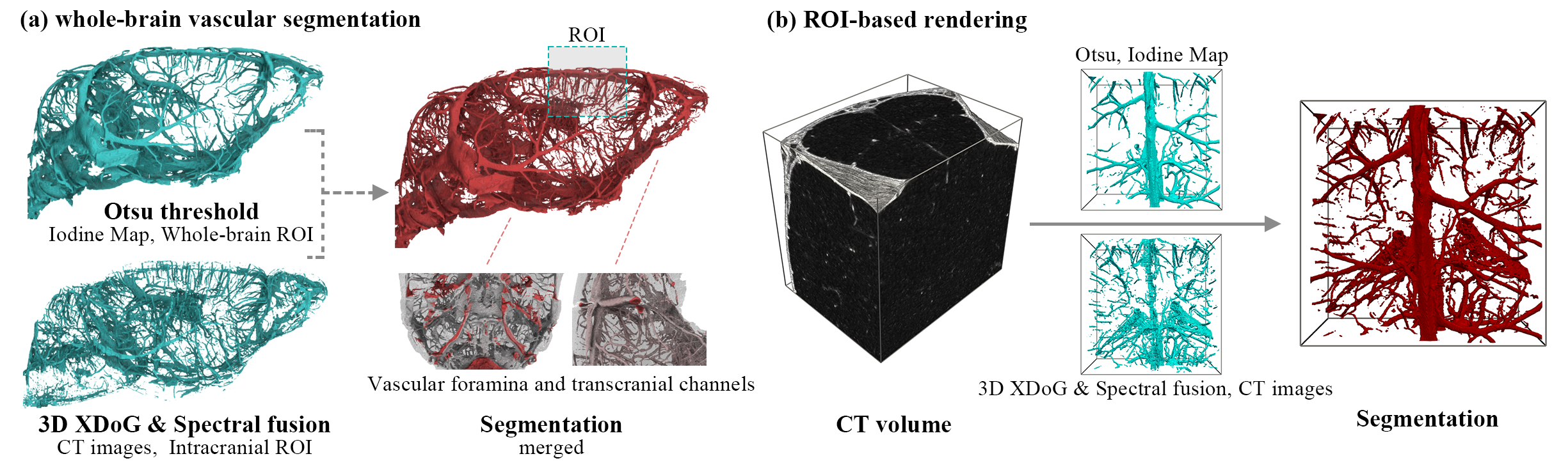}
\caption{Visualization of the reference-annotation construction pipeline of Section~\ref{sec:xdog} on real data, illustrating the construction and visual characteristics of the annotations used for training and evaluation. (a)~Whole-brain vascular annotation combining Otsu thresholding on the iodine map, 3D XDoG with spectral fusion, and the final merged annotation, demonstrating improved vessel continuity and transcranial channel preservation. (b)~ROI-based rendering near the skull boundary, showing the Micro-PCCT volume, 3D XDoG response, and the resulting annotation that effectively resolves bone-vessel signal overlap at peri-skull interfaces. The model-based segmentation comparison is shown separately in Fig.~\ref{fig:qualitative}.}
\label{fig:seg-results}
\end{figure*}

\begin{figure*}[t]
\centering
\includegraphics[width=0.9\textwidth]{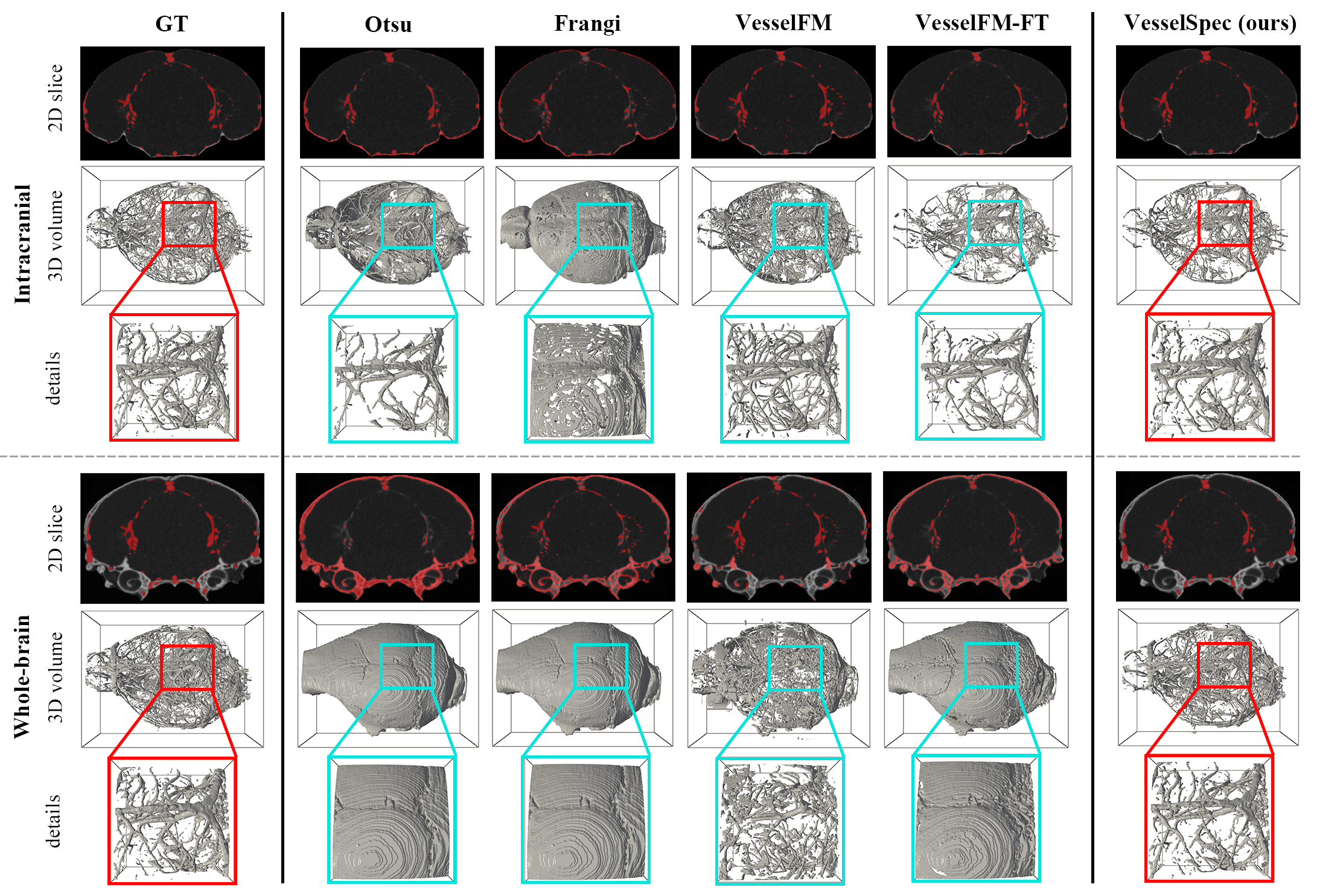}
\caption{Qualitative comparison of cerebrovascular segmentation methods, with intracranial (top) and whole-brain (bottom) results. Columns, left to right: reference annotation (3D XDoG spectral-edge fusion, manually corrected in ITK-SNAP), Otsu, Frangi, VesselFM zero-shot, VesselFM fine-tuned, and VesselSpec (ours), each shown as 2D slices, 3D renderings, and zoomed details. VesselSpec suppresses bone artifacts at skull boundaries and preserves fine vessel continuity.}
\label{fig:qualitative}
\end{figure*}

\subsection{Topological Accuracy}
\label{sec:tubedice}

\begin{table}[t]
\centering
\caption{TubeDice (whole-brain) on the two held-out healthy mice (A and B),
covering all models of Table~\ref{tab:main-results}. Higher values indicate
better preservation of tubular vessel structure. The TTA row is excluded
from best-per-column comparison; best value per column in bold.}
\label{tab:tubedice}
\small
\setlength{\tabcolsep}{6pt}
\begin{tabular}{lcc}
\toprule
\textbf{Method} & \textbf{A} & \textbf{B} \\
\midrule
VesselSpec-3ch (3ep+TTA) & 0.722 & 0.607 \\
VesselSpec-3ch (3ep) & \textbf{0.712} & \textbf{0.608} \\
nnU-Net (2ch) & 0.689 & 0.569 \\
VesselSpec-3ch (1ep) & 0.646 & 0.538 \\
FT-Iodine (3ep) & 0.644 & 0.565 \\
nnU-Net (3ch) & 0.627 & 0.625 \\
FT-Iodine (1ep) & 0.610 & 0.541 \\
FT-Total (3ep) & 0.568 & 0.459 \\
FT-Total (1ep) & 0.550 & 0.426 \\
VesselSpec-2ch (1ep) & 0.505 & 0.360 \\
3ch from scratch & 0.497 & 0.458 \\
VesselSpec-2ch (3ep) & 0.447 & 0.297 \\
VesselFM zero-shot & 0.343 & 0.265 \\
2ch from scratch & 0.232 & 0.169 \\
\bottomrule
\end{tabular}
\end{table}

Voxel-wise Dice does not distinguish a fragmented mask from a connected
vascular network, so we additionally report TubeDice
(Table~\ref{tab:tubedice}). VesselSpec-3ch (3ep) achieves higher TubeDice
than nnU-Net(2ch) on both held-out animals (0.712 and 0.608 compared with
0.689 and 0.569). It also exceeds nnU-Net(3ch) on animal A (0.712 compared
with 0.627) but is lower on animal B (0.608 compared with 0.625). TTA adds a
small gain on animal A (0.722 compared with 0.712) while remaining essentially
unchanged on animal B (0.607 compared with 0.608). Together with the Dice results, this indicates that the
spectral prior translates mainly into better recovery of thin, topologically
vulnerable vessels rather than into bulk overlap gains.

\subsection{Leave-One-Animal-Out Evaluation}
\label{sec:loao}

To probe robustness beyond the two held-out animals, we ran a six-fold
leave-one-animal-out (LOAO) evaluation over the development cohort under a
one-epoch budget. This evaluation uses the one-epoch budget to keep the
six-fold retraining tractable, and is intended to assess cross-animal
robustness rather than absolute performance; it is therefore not directly
comparable to the three-epoch held-out results of
Section~\ref{sec:seg-results}. VesselSpec-3ch achieved a whole-brain Dice of
0.745$\pm$0.055 and TubeDice of 0.604$\pm$0.086 across folds, versus
0.456$\pm$0.148 Dice and 0.398$\pm$0.144 TubeDice for VesselSpec-2ch. The
three-channel advantage is thus consistent across animals, and its margin
is larger in TubeDice ($+$21 points) than in Dice, in line with the
held-out results.

\subsection{External Zero-Shot Validation on Public Micro-CT Data}
\label{sec:external}

As a control for the modality-specificity of the zero-shot failure reported
above, we applied the same pretrained VesselFM weights, without any
fine-tuning, to an external public synchrotron X-ray microtomography
dataset of mouse brain vasculature (MTNeuro hosted on BossDB~\citep{quesada2022mtneuro,prasad2020thalamocortical}; four 256$^2\times$128
sub-volumes at 1.17~$\mu$m from cortex, striatum, ventral posterior
thalamus, and zona incerta). There, zero-shot segmentation reached Dice
0.446$\pm$0.103 (mean $\pm$ standard deviation across the four sub-volumes; per region:
cortex 0.565, ventral posterior thalamus 0.502, zona incerta 0.432,
striatum 0.287), with corresponding mean clDice 0.444 and mean TubeDice
0.470 over the same sub-volumes---substantially higher than the whole-brain
Dice values of 0.262 and 0.157 achieved by the same weights on our Micro-PCCT
data. The dominant failure mode on
the external data is over-segmentation of white-matter fiber tracts in the
striatum (predicted volume 2.7 times the reference volume), a different error
signature from the bone-vessel confusion seen on Micro-PCCT. This contrast supports the view that the pretrained model lacks representative
training data for this domain, motivating the adaptation strategy in this
work. We note, however, that the two datasets differ in spatial resolution
(23~$\mu$m compared with 1.17~$\mu$m), anatomical coverage (whole brain compared with four
local sub-volumes), and annotation method; this comparison therefore
provides external contextual evidence rather than a controlled modality
test.

\subsection{Skeletonization and Graph Quantification}
\label{sec:skel-results}

We evaluate skeleton quality before and after OGMC topology completion. In a
representative case (the stroke mouse at 4 days post-induction), the raw
skeleton contained 257
connected components and 839 endpoints. After OGMC gap filling, 67 new
connections were established, reducing connected components to 194
($-$24.5\%) and connecting 134 of the 839 endpoints. (The reduction from 257
to 194 rather than 190 reflects four connections that bridged endpoints
within already-connected components, forming cycles rather than further
reducing the component count.) The remaining 705
unconnected endpoints largely correspond to true vascular termini
(apparent vascular termini) rather than fractures, as they failed the multi-level
directional and distance constraints. This conservative bias toward
precision over recall is desirable for downstream
quantification, where false connections would bias branch-length,
connected-component, and endpoint measurements.

\subsection{Application Demonstration: Longitudinal Monitoring in GL261 Glioma}
\label{sec:glioma}

The longitudinal demonstrations show the framework's ability to repeatedly
extract and quantify the cerebrovascular network from the same animal at
multiple time points, providing intrasubject ROI-level longitudinal
quantification. All scans were acquired under the same protocol using the
same head-fixation apparatus. At each time point, the local ROI was manually
positioned at the same intracranial anatomical location and confirmed using
consistent skull and brain landmarks. Formal interscan image registration
was not applied, so the analysis compares matched anatomical ROIs rather than
corresponding individual vessel segments; automated longitudinal registration
is reserved for future work. The resulting metrics respond to vascular changes expected
from each disease model. They are reported as application-level feasibility
demonstrations of the method, not as population-level biological conclusions.
Each demonstration involves a single animal (n$=$1) and constitutes
feasibility-level evidence.

One GL261 glioma-bearing mouse was scanned at 6, 11, and 20~days
post-inoculation. A $112^3$-voxel ROI centered on the tumor core was
analyzed at each time point (Table~\ref{tab:glioma}). Vascular density rose
initially at 11 days (CBV 1.300\% to 1.460\%) and then fell at 20 days
(1.230\%), whereas
connected components and endpoints increased, illustrating how the pipeline
captures intrasubject changes in density and topology over time.

\begin{figure}[tb]
\centering
\includegraphics[width=0.9\columnwidth]{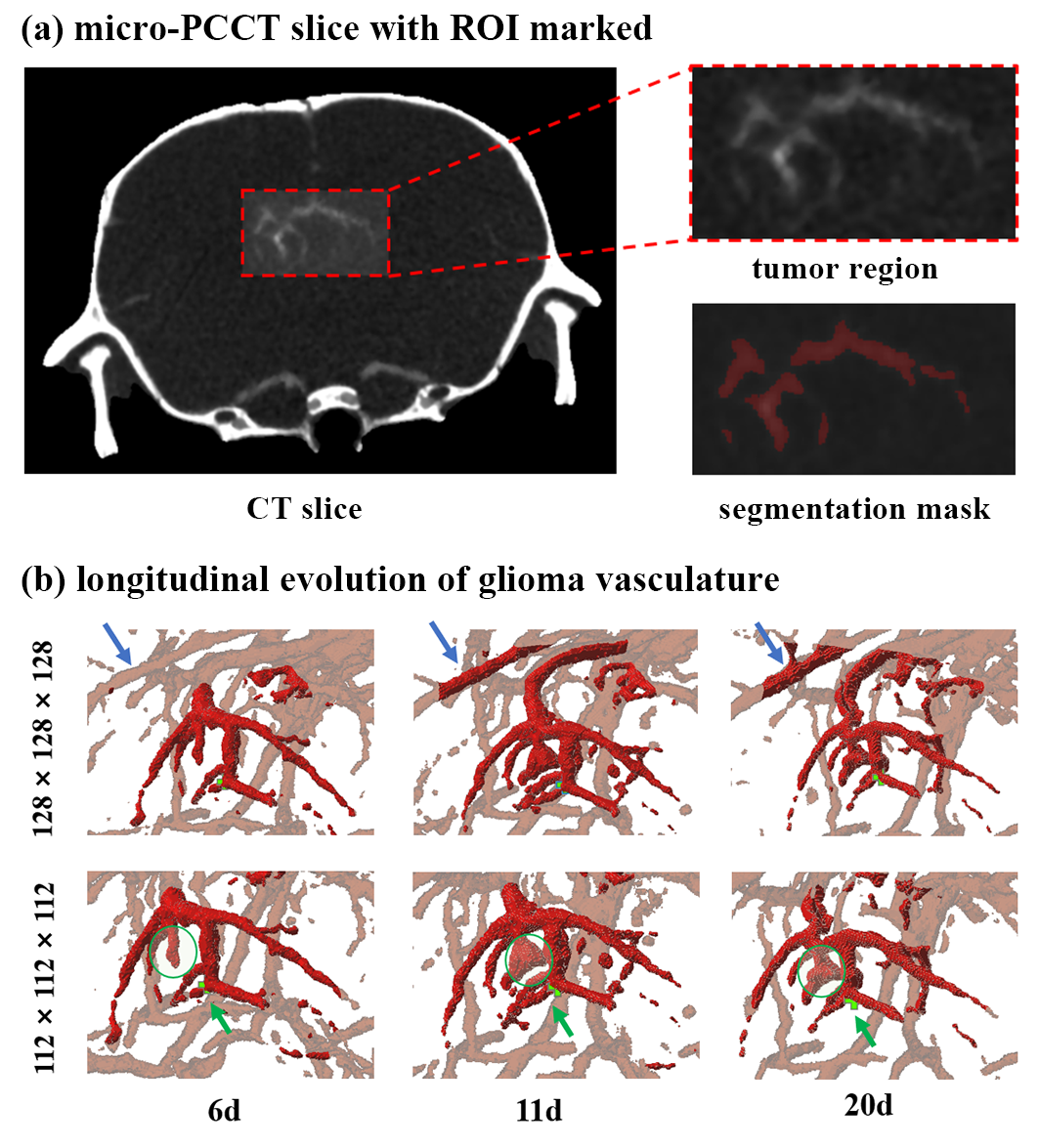}
\caption{Longitudinal visualization of glioma vascular remodeling. (a)~A representative Micro-PCCT slice with the tumor ROI marked and the corresponding segmentation mask. (b)~3D vascular rendering within the tumor ROI at 6, 11, and 20~days post-inoculation, showing time-dependent changes in local vascular density and network organization.}
\label{fig:glioma}
\end{figure}

\begin{table}[t]
\centering
\caption{GL261 glioma longitudinal quantitative metrics
(ROI: $112^3$ voxels, 23~$\mu$m).}
\label{tab:glioma}
\small
\setlength{\tabcolsep}{2.5pt}
\begin{tabular}{llccc}
\toprule
\textbf{Category} & \textbf{Metric} & \textbf{6d} & \textbf{11d} & \textbf{20d} \\
\midrule
Density
 & CBV (\%) & 1.300 & \textbf{1.460} & 1.230 \\
\midrule
Morphology
 & Max diameter (mm) & 0.231 & 0.212 & 0.203 \\
\midrule
\multirow{2}{*}{Branching}
 & Mean branch length (mm) & 0.653 & 0.654 & 0.387 \\
 & Branch count & 8 & 9 & \textbf{13} \\
\midrule
\multirow{2}{*}{Topology}
 & Connected components & 3 & 4 & \textbf{6} \\
 & Endpoints & 10 & 12 & \textbf{18} \\
\bottomrule
\end{tabular}
\end{table}

\subsection{Application Demonstration: Longitudinal Monitoring in Photothrombotic Stroke}
\label{sec:stroke}

One photothrombotic (PT) stroke mouse was scanned at 4, 14, and 21~days
post-induction. A
$96^3$-voxel ROI centered on the infarct core was analyzed at each time
point (Table~\ref{tab:stroke}). CBV decreased from 4 to 14 days and then
partially recovered at 21 days, whereas connected components fell from 26 to 2 and the
largest-component ratio rose to 83.30\%, demonstrating sensitivity to
longitudinal changes in network organization. As with the glioma
demonstration, this is a single-animal demonstration (n$=$1) providing
feasibility-level evidence.

\begin{figure}[tb]
\centering
\includegraphics[width=0.82\columnwidth]{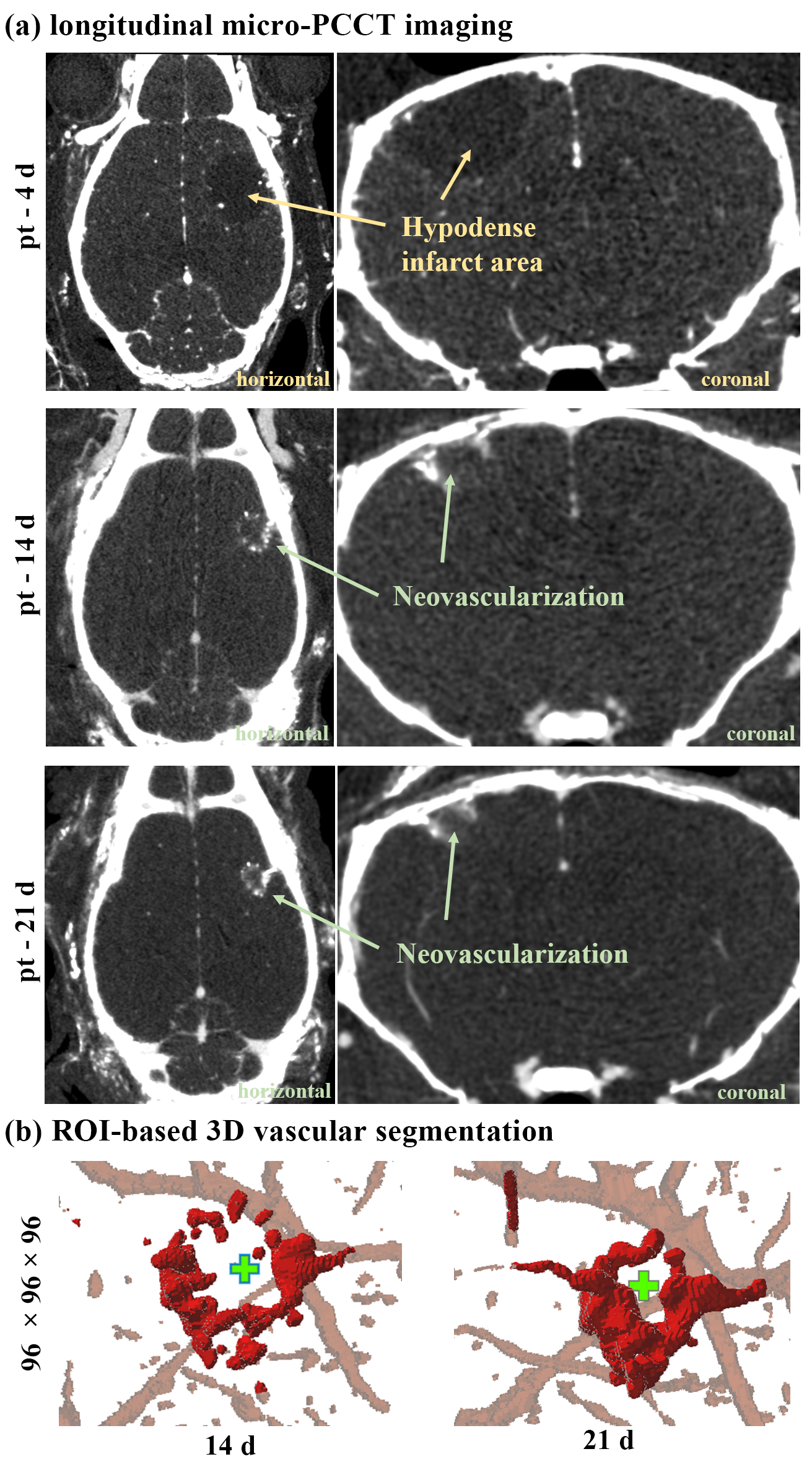}
\caption{Longitudinal visualization of photothrombotic stroke vascular remodeling. (a)~Representative horizontal and coronal Micro-PCCT slices at 4, 14, and 21~days post-induction. (b)~ROI-based 3D vascular renderings at 14 and 21~days illustrating time-dependent vascular recovery and topological convergence within the lesion-centered ROI.}
\label{fig:stroke}
\end{figure}

\begin{table}[t]
\centering
\caption{Photothrombotic stroke longitudinal quantitative metrics
(ROI: $96^3$ voxels, 23~$\mu$m).}
\label{tab:stroke}
\small
\setlength{\tabcolsep}{2.5pt}
\begin{tabular}{llccc}
\toprule
\textbf{Category} & \textbf{Metric} & \textbf{4d} & \textbf{14d} & \textbf{21d} \\
\midrule
Density
 & CBV (\%) & 2.310 & 1.570 & 2.010 \\
\midrule
\multirow{2}{*}{Branching}
 & Bifurcation count & 33 & 10 & 6 \\
 & Endpoint count & 85 & 44 & 19 \\
\midrule
\multirow{2}{*}{Topology}
 & Connected components & 26 & 17 & \textbf{2} \\
 & Largest component (\%) & 65.90 & 51.60 & \textbf{83.30} \\
\bottomrule
\end{tabular}
\end{table}

\subsection{Representative Cross-Model Comparison}
\label{sec:cross-disease}

The two models expose opposite topological trajectories under the same
analysis pipeline. In the glioma ROI, vascular density rose and then fell
whereas connected components and endpoints increased, consistent with
progressive network fragmentation during tumor growth. In the stroke ROI,
density partially recovered and the network consolidated toward a single
dominant component, consistent with reperfusion and structural
reorganization within the lesion. That one pipeline resolves these divergent,
model-appropriate patterns from the same set of metrics is itself a validation
signal: the measurements track real, expected vascular changes rather than a
fixed processing artifact. These results therefore characterize framework
sensitivity and intrasubject
measurement capability. Because each model includes a single mouse, they serve
as application-level demonstrations rather than population-level biological
conclusions, which would require larger cohorts.

\section{Discussion}
\label{sec:discussion}

\textbf{A bounded capability for intact-skull Micro-PCCT.}
The claim of this work is deliberately bounded: to our knowledge, no prior
study has produced a voxel-wise, quantifiable whole-brain cerebrovascular
network from in vivo photon-counting micro-CT through an intact skull. Prior micro-CT studies
have included automatic reconstruction of ex vivo coronary networks
~\citep{lee2007microctcoronary}, regional vascular measurements
ex vivo~\citep{chugh2009measurement},
or contrast-enhanced vascular visualization in vivo~\citep{starosolski2015ultra}, whereas existing
whole-brain segmented vascular networks were obtained predominantly from ex
vivo preparations~\citep{quintana2019cerebral,walchli2021hierarchical,todorov2020machine}.
In vivo cerebral angiography is also well established across MRI, ULM, and
optical methods, and this work does not claim priority in those settings. The
specific contribution is the combination of material-resolved micro-CT, an
intact skull, whole-brain coverage, and an analysis-ready vascular network.
Material decomposition provides the information needed to attempt this task;
the present results establish its technical feasibility in the studied
preclinical setting.

\textbf{Contribution of spectral material channels.}
The ablation over input channels and training budgets
(Table~\ref{tab:main-results}) indicates that the calcium (HAP) channel is
associated with the largest measured gain. Adding it lifts peri-skull Dice
from 0.558 and 0.273 to 0.860 and 0.661 at the one-epoch budget and yields
more stable performance across the evaluated budgets. This is consistent with
the calcium map representing the anatomy that creates the bone-vessel
ambiguity. The iodine
channel, despite isolating the contrast agent physically, adds limited and
unstable value on top of the total-energy image, and the two-channel
variant overfits with longer training---a negative result that
argues against assuming that the contrast-agent map is necessarily the most
informative additional input. From-scratch models recover only one-third to
four-fifths of the fine-tuned performance, supporting the value of pretrained
vascular representations. We therefore interpret the results as evidence that
material channels can complement, rather than replace, learned vascular
features. Rather than requiring a model to infer bone-vessel separation from
ambiguous attenuation alone, the calcium map makes the dominant confounder
explicit during reference construction and model adaptation. The external
synchrotron experiment remains contextual evidence of modality shift, not an
external validation of the proposed adapted model.

\textbf{Feasibility of intrasubject longitudinal measurements.}
The framework permits repeated segmentation and common ROI-wise vascular
measurements in the same animal. This is technically useful for studying
remodeling, for which high-fidelity whole-brain networks have otherwise been
obtained predominantly from terminal preparations. The current longitudinal
examples are feasibility demonstrations, however, and do not establish a
replacement for cross-sectional cohorts or support disease-specific biological
inference. The Micro-PCCT platform can accommodate different vascular contrast
agents because agent-specific basis-material decomposition tables are
available~\citep{zhouenze2025}, and the downstream segmentation and
quantification stages operate on the resulting contrast-agent and calcium
channels. Larger longitudinal cohorts are needed to assess reproducibility
across animals and biological sensitivity to specific disease processes.

\textbf{Limitations.}
Several limitations remain.
(1)~Sample size: the whole-volume segmentation evaluation uses two held-out
healthy mice (complemented by six-fold LOAO over the development cohort),
and the longitudinal study uses one mouse per disease model. This design is intended to validate
intrasubject reproducibility and sensitivity rather than to estimate
population-level remodeling, and the per-model findings are accordingly
descriptive; disease-specific biological conclusions require larger cohorts.
We therefore present the disease-model results as framework-validation
demonstrations. Because the Micro-PCCT system is operated in house, the
validation cohort can be expanded under the same acquisition protocol in
future work.
(2)~Resolution: the 23~$\mu$m isotropic voxel size limits detection of
capillaries below this diameter. Higher-resolution ex vivo scanning
(10.5~$\mu$m) is feasible with our system but incompatible with longitudinal
in vivo imaging.
(3)~Contrast-agent variability: in our normal-mouse cohort, whole-brain CBV
ranged from 3.46--6.04\%, a range that brackets the 5.8$\pm$0.4\% reported
by an ex vivo casting study~\citep{chugh2009measurement}, providing a
plausibility check for our in vivo measurements. Differences in
contrast-agent type and injection protocol nonetheless require
standardization for cross-subject comparison.
(4)~Material decomposition accuracy: partial-volume effects at skull
boundaries cause residual signal leakage in iodine maps, which spectral-edge
fusion mitigates but does not fully eliminate.
(5)~Within-development-cohort validation: training and validation patches from
the six development animals were partitioned at the patch level (stride 64,
window $128^3$), creating substantial spatial overlap between neighboring patches.
This patch-level split, while standard in many segmentation pipelines, can
yield optimistic validation metrics for checkpoint selection. The reported
test-set results remain unaffected, as the two held-out animals were excluded
entirely.
(6)~Reference-standard quality: all reference annotations---used both for
training and for evaluation---were initialized by the same semi-automatic
3D XDoG spectral-edge fusion pipeline, then reviewed and corrected in
ITK-SNAP before final approval. The evaluated model outputs were not used
during this process. These masks are operational image-derived references,
not histological ground truth, and a systematic bias shared by their
initialization may remain. A wholly manual trace would not resolve this
limitation in the present modality: fine vessels vary markedly in apparent
caliber and contrast filling, and at the partial-volume limit a vessel,
noise, and residual bone leakage are not consistently distinguishable from
a single image channel. Spectrally guided candidate construction therefore
uses the material information available in the acquisition before expert
correction. Orthogonal high-resolution validation and multi-rater uncertainty
analysis are needed to characterize the remaining reference uncertainty.

(7)~Longitudinal registration: formal interscan image registration was
not applied in the longitudinal demonstrations. The ROI at each time point was
manually localized to the same intracranial anatomical position and confirmed
using skull and brain landmarks. Within-ROI structural changes (tumor growth,
infarct remodeling) may nevertheless shift local vessel geometry, so the
reported results should be interpreted as intrasubject measurements from
matched anatomical ROIs rather than tracking of individual vessel segments.
Automated longitudinal registration is a future extension.

(8)~Sex representation: all animals in this study were male C57BL/6J mice.
Sex-based biological differences were therefore not evaluated, and the
generalizability of the reported segmentation and longitudinal findings to
female mice remains to be established.

\textbf{Generalizability.}
The framework is not inherently limited to cerebrovascular imaging. The
spectral channel-driven segmentation strategy could extend to small-animal
organs where Micro-PCCT material decomposition can separate target structures
from confounding tissues (e.g.,\ hepatic vasculature from calcifications), and
the skeletonization and quantification modules are organ-agnostic. The same
physical premise may extend to human imaging because bone-vessel overlap is a
detector-physics problem, not an anatomical one: iodine and calcium
produce overlapping attenuation in energy-integrating CT, and this overlap
also occurs at the skull base, carotid canal, and circle of Willis in
human CT angiography, where iodine-filled vessels lie against dense bone and
conventional workflows rely on bone subtraction or dual-energy bone removal.
The material-channel principle requires only that the contrast agent and the
confounding tissue be spectrally separable, which is a quantity
photon-counting detectors can estimate across subject species and
anatomical scale; clinical photon-counting CT performs such material
decomposition natively, although the required material channels are not
available in every clinical protocol.

What does not transfer is the specific network trained here, since human
anatomy, scale, and acquisition parameters differ substantially. What does
potentially transfer is the methodological principle: photon-counting material channels
provide explicit physical priors for bone-vessel separation, and this
channel-preserving adaptation strategy is architecture-agnostic. Whether
this principle yields comparable gains in clinical photon-counting CT
angiography requires dedicated human-data validation, which is beyond the
scope of this preclinical study.

\section{Conclusion}
\label{sec:conclusion}

We presented a Micro-PCCT framework for intact-skull in vivo mouse
cerebrovascular network extraction and analysis. Material decomposition
supplies co-registered total-energy, iodine, and calcium maps; a 3D XDoG
spectral-edge fusion generates reviewable reference candidates that are
manually corrected; channel-preserving adaptation of a vessel segmentation
foundation model converts the spectral maps into accurate vessel masks; and
topology-preserving skeletonization with graph-based metrics yields
quantitative, analysis-ready vascular networks. Evaluated under an
animal-level split on held-out healthy mice, the framework raised
peri-skull Dice from 0.063 and 0.064 in zero-shot use to 0.805 and 0.735,
was comparable to a fully supervised nnU-Net baseline in whole-brain Dice and
achieved higher TubeDice than the two-channel nnU-Net baseline on both held-out
animals.
The single-animal longitudinal demonstrations establish feasibility for
intrasubject quantification in manually matched anatomical ROIs; they do not
replace terminal cohort designs or support population-level inference. The
framework demonstrates how domain knowledge---spectral
decomposition physics, multiscale edge theory, and vascular topology
constraints---can be embedded into a data-driven framework to overcome the
cold-start problem of a new imaging modality. More broadly, photon-counting
material channels can serve as explicit physical priors for vessel
segmentation wherever contrast material and confounding tissues are
spectrally separable. This material-channel principle may motivate future
clinical evaluation, but its transferability to human photon-counting CT
angiography remains to be established.

\section*{CRediT authorship contribution statement}
Siyi Huang: Conceptualization, Methodology, Software, Investigation, Writing --
original draft. Enze Zhou: Resources, Data curation. Xin Han: Validation, Data
curation. Zehao Yang: Investigation. Linhan Yang: Investigation.
Shaoyang Wang and Guanyu Yang: Supervision, Writing -- review \& editing.
Tianwu Xie: Supervision, Funding acquisition, Writing -- review
\& editing. Qian Liu: Supervision, Project administration.

\section*{Declaration of competing interest}
The authors declare that they have no known competing financial interests or
personal relationships that could have appeared to influence the work reported
in this paper.

\section*{Funding}
This work was supported by the National Natural Science Foundation of China
(grant numbers 12475315 and 32227801) and the Shanghai Explorer Plan Project
(grant number 24TS1411400). The funders had no role in the study design, data
collection, analysis, interpretation of the results, manuscript preparation,
or decision to submit the article.

\section*{Ethics approval}
All animal experiments were approved by the institutional animal ethics
committee (approval No. HNUAUCC-2022-0091) and were
performed in accordance with the national regulations on the administration
of laboratory animals.

\section*{Declaration of generative AI and AI-assisted technologies in the manuscript preparation process}
During the preparation of this work, the authors used Kimi (Moonshot AI),
Claude (Anthropic), and Codex (OpenAI) to improve the readability and language
of the manuscript and submission materials. These tools were not used to
generate or alter experimental data, images, analyses, numerical results, or
references. The reference list was managed manually by the authors; the
language models were not used to invent, select, or validate citations. The
authors manually reviewed and edited every AI-assisted change,
checked scientific statements and numerical values against the experimental
records, and verified citations and DOIs against the bibliography and source
publications. The authors take full responsibility for the content of the
published article.

\section*{Data availability}
The analysis code and model configurations are publicly available at
\url{https://github.com/siyi424/micro-pcct-vesselspec}. Pretrained VesselSpec
weights are available from Baidu Netdisk at
\url{https://pan.baidu.com/s/1CixI0yT_RJf-FjJ1WA0BIQ?pwd=myvr} (access code:
\texttt{myvr}). The project-specific Micro-PCCT imaging dataset and
voxel-level vessel annotations are publicly available on Zenodo at
\url{https://zenodo.org/records/24686548}. The public code release includes the
3D XDoG spectral-edge fusion annotation pipeline, the PreSeg ROI extraction
model, the VesselSpec weights (1-channel, 2-channel, and 3-channel variants;
1-epoch and 3-epoch checkpoints),
and the skeletonization and graph quantification pipeline (including
the definitions and implementations of all 80 quantitative descriptors).

\section*{Acknowledgments}
The authors thank the colleagues who assisted with animal experiments and
image acquisition.


\end{document}